\documentclass[10pt,cameraready]{ieeeconf}
\usepackage{booktabs}
\usepackage{microtype}
\graphicspath{{figures/}}
\newcommand{\Revision}[1]{#1}
\newcommand{\Edit}[1]{#1}

\newcommand{\TaskDiagram}[1]{#1}
\makeatletter
\addauthor{Zihao Quan}{1}
\addauthor{Hang Chen}{1}
\addauthor{Jun Du}{1}
\addauthor{Qing Wang}{1}
\addauthor{Sabato Marco Siniscalchi}{2}
\addauthor{Ya Jiang}{1}
\addauthor{Boyuan Dong}{1}
\addauthor{Shuaipeng Zhang}{1}
\addaffiliation{1}{University of Science and Technology of China, Hefei, China}
\affiliationbreak
\addaffiliation{2}{University of Palermo, Palermo, Italy}

\appto\ieeeconf@@maketitle{%
  \begin{minipage}{\textwidth}
    \def\@captype{figure}%
    \centering
    \TaskDiagram{\includegraphics[width=\linewidth]{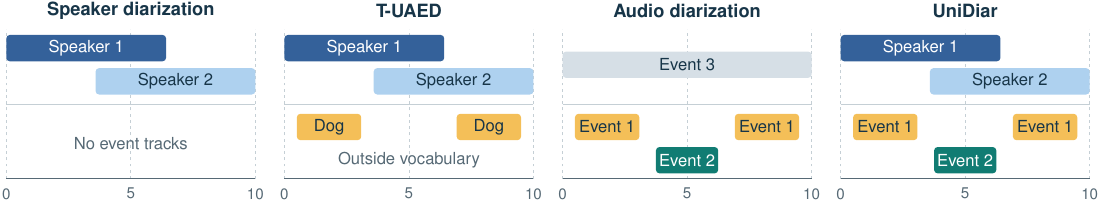}}
    \caption{Illustrative targets for the same clip (time in seconds). A dog barks twice, and glass breaks while both speakers are talking. Here the T-UAED vocabulary includes dog barks but excludes breaking glass. Audio diarization groups all speech on one track (Event~3). UniDiar assigns both barks to Event~1 and the breaking glass to Event~2 while keeping the speakers distinct.}
    \label{fig:tasks}
  \end{minipage}\par
  \vskip 1em
}
\makeatother
\title{UniDiar: Joint Diarization of Speakers and Anonymous~Sound~Events\thanks{This work has been submitted to the IEEE for possible publication. Copyright may be transferred without notice, after which this version may no longer be accessible.}}
\begin{document}
\maketitle
\begin{abstract}
\Revision{We study how to track individual speakers and recurring non-speech sounds in a conversation without speaker enrollment or a predefined event vocabulary.}
\Revision{Within each window, we group speech intervals by speaker and non-speech intervals by sound category.}
We introduce \textbf{UniDiar}\Revision{, which predicts both sets of anonymous tracks} from single-channel audio.
Speaker and event queries interact in a shared decoder. \Edit{Each group has its own output heads and uses permutation-invariant matching.}
\Revision{Across three meeting corpora, UniDiar achieves a macro-average speaker diarization error rate (DER) of 13.30\%, compared with 13.06\% for our clean speaker-only baseline.}
\Revision{The same model achieves 38.31\% audio DER on DESED.}
\Revision{In a separate study on synthetic mixtures,} UniDiar achieves 16.34\% speaker DER \Revision{and} 28.68\% non-speech event DER. \Revision{Compared with a system that learns query roles, UniDiar reduces event DER by 1.94 percentage points at a cost of 0.10 points in speaker DER.}
\end{abstract}


\begin{figure*}[t]
\centering
\includegraphics[width=\textwidth]{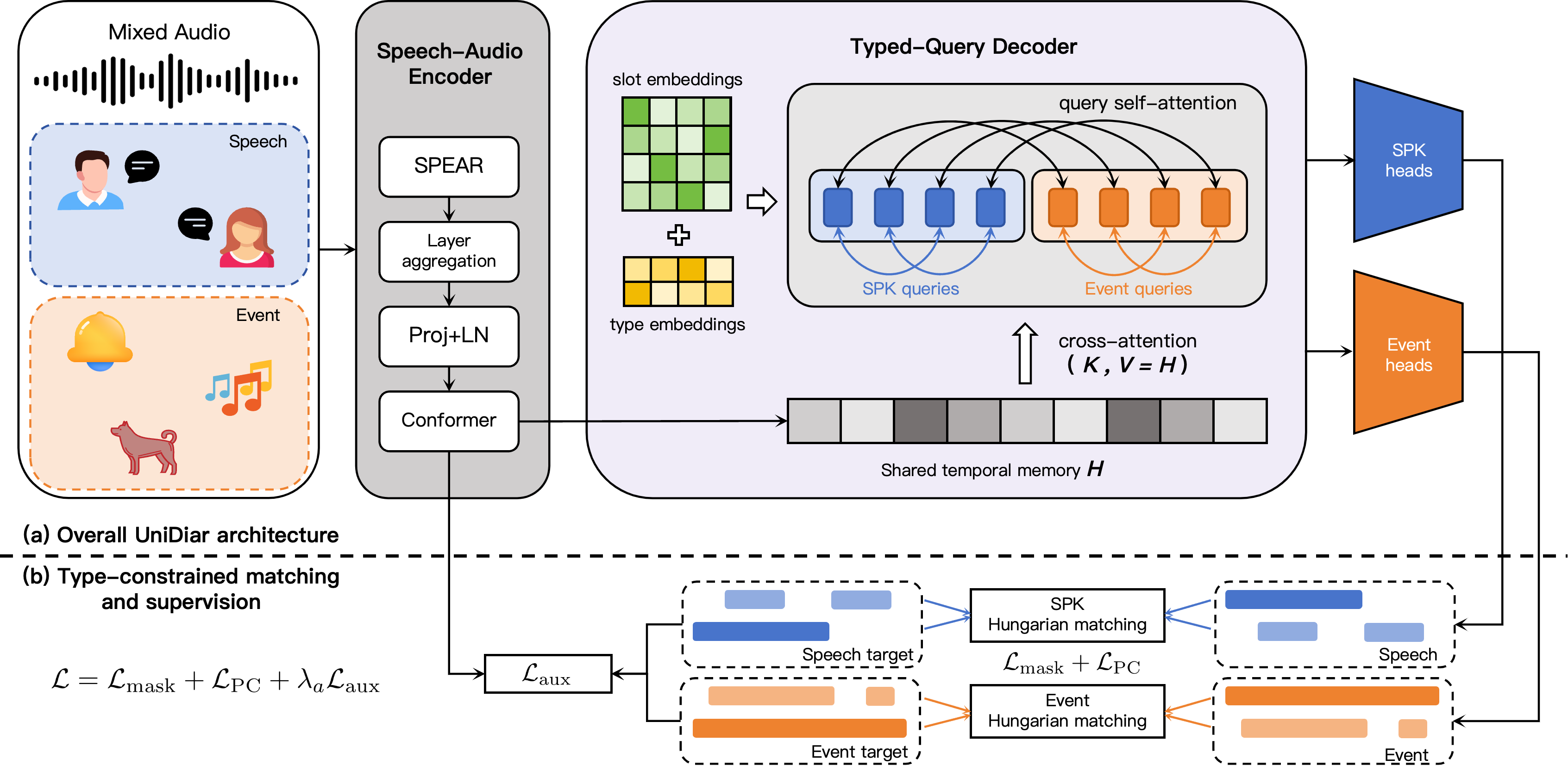}
\caption{UniDiar. (a) \Revision{All queries attend to one another and to a shared acoustic memory. Each type has separate mask and presence heads.} (b) \Revision{We match the gated tracks in \eqref{eq:presence_gate} to references of the same type, then supervise the ungated masks using these assignments. The auxiliary heads act directly on the encoder during training.} Query counts are illustrative.}
\label{fig:architecture}
\end{figure*}

\section{Introduction}
\Revision{A dog barks twice during a conversation. Was the same person speaking both times? Who was speaking when a glass broke?}
\Revision{In Fig.~\ref{fig:tasks}, the first bark overlaps only Speaker~1, the second only Speaker~2, and the breaking glass overlaps both.}
Answering \Revision{these questions} requires a timeline that \Revision{links recurring sounds and distinguishes individual speakers.}
\Revision{For example, a listener can select the first bark on the timeline and follow its track to the second occurrence without entering a text label.}

Speaker diarization \Revision{groups speech intervals by individual}~\cite{6135543,9003959,horiguchiEndtoendSpeakerDiarization2020,9052974}, \Revision{whereas} sound event detection \Revision{typically groups all speech under one label}~\cite{9524590}.
Unified audio event detection (UAED)~\cite{10888080} \Revision{brings these tasks together.}
Its Transformer variant, T-UAED, uses \Edit{speaker embeddings as speaker queries and a learned query for each predefined sound class.}

\Edit{With \emph{Dog} in its vocabulary, T-UAED can answer the first question.}
\Edit{If breaking glass is absent from the vocabulary, T-UAED has no dedicated output for it.}
\Revision{Removing class names after detection leaves this restriction intact.}
\Revision{SA-UAED~\cite{lan2026sauaed} further links laughter and coughing to the people who produce them.}
\Edit{We ask who spoke \emph{during} a sound, regardless of who or what produced it.}

\Edit{Timestamped captions describe speakers and sounds in text}~\cite{bhosale2026tac2,qwen2026captioner}.
\Edit{Diarization also requires deciding which intervals belong on the same track.}
Audio \Revision{diarization}~\cite{werning2026audiodiarizationnewparadigm} \Revision{groups recurring sounds} without a predefined \Revision{inventory or prompts.}
\Edit{Under the DESED convention, all speech forms one category. Changing who speaks during the second bark thus leaves the target unchanged.}

\Edit{We apply two grouping rules on a common timeline.}
\Edit{Two speakers require two tracks, whereas barks from two dogs share one category track.}
\Edit{The same event query can represent barking in one clip and a doorbell in another.}
\Edit{We can renumber tracks independently within each set, as in} permutation-invariant training~\cite{yu2017pit}.
Exchanging a speaker track with an event track \Revision{can change} which intervals count as speech.
\Revision{When the two tracks coincide, timing alone} cannot distinguish their roles.
\Edit{We therefore let queries share acoustic evidence across types while predicting and matching tracks separately by type.}

\Edit{Our contributions are threefold.}
\begin{enumerate}
\item \Edit{To our knowledge, this is the first formulation of joint diarization in which individual speakers and anonymous non-speech categories form two independently permutable sets of activity tracks.}
\item \Edit{We introduce \textbf{UniDiar}, which combines a shared decoder for query interaction with type-specific heads and within-type matching.}
\item \Edit{We evaluate one model on real speaker and audio diarization benchmarks. On jointly annotated mixtures, we compare fixed and learned query roles and assess how mixture training affects speaker DER.}
\end{enumerate}

\section{Method}

\subsection{\Revision{Two sets of anonymous tracks}}
\label{sec:formulation}
Given a single-channel segment $x$ with $T$ output frames, we predict activity for up to $Q_{\mathrm{spk}}$ speakers and $Q_{\mathrm{ev}}$ anonymous non-speech event categories. For $\tau\in\{\mathrm{spk},\mathrm{ev}\}$, the output is
\begin{equation}
\hat{\mathbf Y} =
[\hat{\mathbf Y}^{\mathrm{spk}},\hat{\mathbf Y}^{\mathrm{ev}}],
\qquad
\hat{\mathbf Y}^{\tau}\in[0,1]^{T\times Q_\tau}.
\end{equation}
\Revision{Each speaker column follows one person} across turns. \Revision{Each event column} groups all occurrences of one \Revision{non-speech} category within the segment\Revision{, irrespective of their physical source. Both sets allow simultaneous activity. Training annotations determine which intervals belong together.} The model receives no \Revision{event names} \Revision{or speaker enrollment recordings} at inference.

The binary reference matrix $\mathbf Y^\tau\in\{0,1\}^{T\times Q_\tau}$ includes empty tracks for unused slots. The column order is arbitrary within each type. This gives the task a \emph{partial permutation symmetry} with admissible permutations
\begin{equation}
\mathcal P = \mathfrak S_{Q_{\mathrm{spk}}}
             \times \mathfrak S_{Q_{\mathrm{ev}}},
\label{eq:permutations}
\end{equation}
where $\mathfrak S_n$ denotes all permutations of $n$ elements. \Edit{Tracks can be permuted within each type but never across types. In Fig.~\ref{fig:tasks}, either event index can represent both barks. Splitting them across tracks is an error even with exact boundaries.}

\subsection{\Revision{Shared encoder and typed queries}}
\label{sec:decoder}
\Edit{As shown in Fig.~\ref{fig:architecture}(a), we learn a weighted sum of} SPEAR Base-v2's 12 hidden layers~\cite{yang2026spear}, project the 512-dimensional features to $d=256$, and apply layer normalization. A four-layer Conformer~\cite{gulatiConformerConvolutionaugmentedTransformer2020} (four heads, kernel size 31) yields the shared memory $\mathbf H\in\mathbb R^{T\times d}$.

\Edit{Both types share acoustic evidence but follow different grouping rules. Their queries therefore interact before type-specific prediction.}

\textbf{Query interaction.}
\Edit{Following EEND-M2F~\cite{harkonenEENDM2FMaskedattentionMask2024a}, we use one query per potential track.} Each query starts with a learned slot embedding $\mathbf s_j^\tau\in\mathbb R^d$ and a type embedding $\mathbf e_\tau\in\mathbb R^d$ shared by all slots of its type,
\begin{equation}
\mathbf q^\tau_{j,0}=\mathbf s^\tau_j+\mathbf e_\tau.
\label{eq:query_init}
\end{equation}
We stack both query types in $\mathbf Z^{(0)}\in\mathbb R^{Q\times d}$, with $Q=Q_{\mathrm{spk}}+Q_{\mathrm{ev}}$. The shared Transformer decoder~\cite{vaswaniAttentionAllYou2017} has two layers with four heads and pre-layer normalization. \Edit{The decoder and Conformer both use} 1024 hidden units per feed-forward network and 0.1 dropout. Each decoder layer maps $\mathbf Z$ to $\mathbf Z'$ as follows.
\begin{equation}
\begin{aligned}
\mathbf U &= \operatorname{LN}_1(\mathbf Z),\\
\mathbf V &= \mathbf Z+\operatorname{MHA}_{\mathrm{self}}(\mathbf U,\mathbf U,\mathbf U),\\
\mathbf W &= \mathbf V+\operatorname{MHA}_{\mathrm{cross}}
  (\operatorname{LN}_2(\mathbf V),\mathbf H,\mathbf H),\\
\mathbf Z' &= \mathbf W+\operatorname{FFN}(\operatorname{LN}_3(\mathbf W)).
\end{aligned}
\label{eq:decoder}
\end{equation}
\Edit{Self-attention spans all $Q\times Q$ query pairs. Cross-attention uses $\mathbf H$ as keys and values, producing a $Q\times T$ attention map per head. In the second layer, self-attention lets speaker and event queries exchange acoustic information retrieved in the first. The FFN acts on each query independently.}

\begin{table*}[t]
\centering
\caption{DER (\%) on real recordings. \Revision{The speaker columns score individuals. The DESED column scores anonymous sound categories with speech merged into a single track. The macro-average gives each meeting corpus equal weight. Bold and underlining mark the lowest and second-lowest errors in each column. Training hours count meeting mixtures once. DiariZen parameter counts include the 6.1M Conformer. Dashes indicate unavailable or inapplicable values.}}
\label{tab:main}
\footnotesize
\setlength{\tabcolsep}{2.5pt}
\begin{tabular*}{\textwidth}{@{\extracolsep{\fill}}llrrrrrrr@{}}
\toprule
& & & & \multicolumn{4}{c}{Speaker DER} & Audio DER \\
\cmidrule(lr){5-8}\cmidrule(l){9-9}
Task & Model & Params. (M) & Train (h) & AMI-SDM & AliMeeting-Far & AISHELL-4 & \Revision{Macro} & DESED \\
\midrule
Speaker diarization & EEND-M2F~\cite{harkonenEENDM2FMaskedattentionMask2024a} & 16.3 & -- & 19.83 & \underline{13.20} & 15.56 & \Revision{16.20} & -- \\
 & DiariZen Base$+$~\cite{hanFinetuneStructuredPruning2025} & 100.5 & 288.3 & 15.6 & 17.7 & 11.8 & \Revision{15.03} & -- \\
 & DiariZen Large~\cite{hanFinetuneStructuredPruning2025} & 322.7 & 288.3 & \textbf{14.8} & 16.3 & 11.3 & \Revision{14.13} & -- \\
 & \Revision{Clean speaker-only (ours)} & \Revision{--} & \Revision{288.3} & \Revision{15.31} & \Revision{\textbf{13.10}} & \Revision{\underline{10.78}} & \Revision{\textbf{13.06}} & \Revision{--} \\
\midrule
Audio diarization & BEATs (C4, reimpl.)~\cite{werning2026audiodiarizationnewparadigm} & 95.61 & 278.3 & -- & -- & -- & \Revision{--} & 82.80 \\
 & SPEAR \Revision{(event queries)} & 99.52 & 278.3 & -- & -- & -- & \Revision{--} & \underline{43.25} \\
\midrule
\Revision{Joint} diarization & \textbf{UniDiar} & 101.96 & 288.3 & \underline{14.98} & 14.19 & \textbf{10.73} & \Revision{\underline{13.30}} & \textbf{38.31} \\
\bottomrule
\end{tabular*}
\end{table*}

\textbf{Type-specific output heads.}
We project the shared memory into frame features
\begin{equation}
\mathbf F=\operatorname{LN}(\mathbf H\mathbf W_f+
             \mathbf 1_T\mathbf b_f^\top)\in\mathbb R^{T\times d},
\label{eq:projection}
\end{equation}
where $\mathbf W_f\in\mathbb R^{d\times d}$ and $\mathbf b_f\in\mathbb R^d$ are learned, and $\mathbf 1_T$ is a vector of ones. Let $\mathbf f_t^\top$ be row $t$ of $\mathbf F$ and $(\mathbf z_j^\tau)^\top$ the row for slot $j$ of type $\tau$ in $\mathbf Z^{(2)}$. The mask head $g_\tau$ consists of two $d$-dimensional linear layers with GELU and dropout between them. The frame-level logit is
\begin{equation}
m^\tau_{t,j}=\frac{\mathbf f_t^\top g_\tau(\mathbf z^\tau_j)}{\sqrt d}.
\label{eq:mask_logit}
\end{equation}
A second head predicts a segment-level presence logit $r_j^\tau$ from the same query. Each type has its own pair of heads. Let $\sigma$ denote the logistic sigmoid. We gate every frame by the probability that the track is present anywhere in the segment,
\begin{equation}
\hat Y^\tau_{t,j}=\sigma(m^\tau_{t,j})\,\sigma(r^\tau_j).
\label{eq:presence_gate}
\end{equation}
\Edit{The gate suppresses unused slots. A slot's type fixes its heads and admissible matches, but the speaker or category it represents can vary across segments.}

\subsection{Type-constrained matching and supervision}
\label{sec:matching}
Following DETR~\cite{carionEndtoendObjectDetection2020}, we use Hungarian matching~\cite{kuhn1955hungarian}. \Edit{By \eqref{eq:permutations}, we match the two types independently} (Fig.~\ref{fig:architecture}(b)). Let $\hat{\mathbf y}_j^\tau$ be column $j$ of the gated probabilities in \eqref{eq:presence_gate} and $\mathbf y_k^\tau$ column $k$ of the reference. For each type, we solve
\begin{equation}
\pi_\tau^*\in\arg\min_{\pi\in\mathfrak S_{Q_\tau}}
\sum_{j=1}^{Q_\tau}\mathcal C
(\hat{\mathbf y}^\tau_j,\mathbf y^\tau_{\pi(j)}),
\label{eq:hungarian}
\end{equation}
where the cost combines binary cross-entropy (BCE) and Dice terms~\cite{9878483} for all targets, including empty tracks,
\begin{equation}
\mathcal C(\hat{\mathbf y},\mathbf y)=
\mathcal C_{\mathrm{BCE}}(\hat{\mathbf y},\mathbf y)+
\mathcal C_{\mathrm{Dice}}(\hat{\mathbf y},\mathbf y).
\label{eq:matching_cost}
\end{equation}
We hold \Revision{both assignments} fixed during backpropagation. \Edit{Within-type matching leaves cross-type query self-attention unrestricted.}

\textbf{Mask supervision.}
For each query $j$, we supervise the ungated mask against $\mathbf y^\tau_{\pi_\tau^*(j)}$. We compute BCE directly from the logits $m^\tau_{t,j}$ over all frames and slots of each type. The Dice loss uses $\sigma(m^\tau_{t,j})$ and only queries matched to nonempty targets. The mask loss is
\begin{equation}
\mathcal L_{\mathrm{mask}}=\sum_{\tau\in\{\mathrm{spk},\mathrm{ev}\}}
(\mathcal L_{\mathrm{BCE}}^\tau+\mathcal L_{\mathrm{Dice}}^\tau).
\label{eq:mask_loss}
\end{equation}

\textbf{Presence and count (PC).}
The presence logit $r_j^\tau$ has binary target $a_j^\tau=\max_t Y^\tau_{t,\pi_\tau^*(j)}$. We supervise the framewise speaker count using the gated speaker probabilities in \eqref{eq:presence_gate} and the reference count $c_t=\sum_k Y^{\mathrm{spk}}_{t,k}$. The PC loss is
\begin{equation}
\mathcal L_{\mathrm{PC}}=\lambda_p
(\mathcal L_{\mathrm{pres}}^{\mathrm{spk}}+
 \mathcal L_{\mathrm{pres}}^{\mathrm{ev}})
+\lambda_c\mathcal L_{\mathrm{count}}^{\mathrm{spk}}.
\label{eq:pc_loss}
\end{equation}

\textbf{Auxiliary supervision.}
Two independent linear heads supervise $\mathbf H$ at each frame. The speaker powerset head~\cite{plaquetPowersetMulticlassCross2023a} applies softmax over $2^{Q_{\mathrm{spk}}}$ subsets. For four speakers, the 16 classes cover no speech, single speakers, and all overlaps. The event head uses $Q_{\mathrm{ev}}$ independent sigmoids (10 in the main model) to predict concurrent events.

Each auxiliary head performs Hungarian matching independently of the other head and the decoder, using mean squared error (MSE) as the cost. We apply multiclass cross-entropy (CE) to aligned speaker subsets and BCE to aligned event tracks. The auxiliary and total losses are
\begin{equation}
\begin{aligned}
\mathcal L_{\mathrm{aux}} &=
\mathcal L_{\mathrm{CE,aux}}^{\mathrm{spk}}+\mathcal L_{\mathrm{BCE,aux}}^{\mathrm{ev}},\\
\mathcal L &=\mathcal L_{\mathrm{mask}}+\mathcal L_{\mathrm{PC}}
+\lambda_a\mathcal L_{\mathrm{aux}}.
\end{aligned}
\label{eq:total_loss}
\end{equation}
At inference, we discard both auxiliary heads and use only the decoder's gated activity probabilities in \eqref{eq:presence_gate}.

\section{Experimental setup}
\label{sec:exp}
\Revision{We use two training regimes to answer different questions.}
\Revision{First, we assess a single model on established speaker and audio diarization benchmarks.}
\Revision{Second, we \Edit{use jointly annotated mixtures to examine query interaction, output heads, and role assignment.}}

\subsection{\Revision{Three-corpus training and real recordings}}
\textbf{\Revision{Meeting mixtures.}}
We overlay non-speech clips from AudioSet Strong~\cite{9414579,7952261} on AMI~\cite{carlettaAMIMeetingCorpus2006a}, AliMeeting~\cite{9746465}, and AISHELL-4~\cite{fuAISHELL4OpenSource2021}.
\Revision{The mixtures retain} the original speaker timing and 288.3\,h \Revision{of meeting audio.}
We exclude clips with any of the eight Speech subtree labels and discard nonpositive-duration annotations, leaving 42,569 clips (115.4\,h).

\begin{table*}[t]
\centering
\caption{Speaker errors (\%) with three-corpus training. $\Delta$ is UniDiar minus clean speaker-only DER in percentage points, with paired 95\% confidence intervals. Miss, false alarm (FA), and confusion are rounded independently.}
\label{tab:attribution}
\footnotesize
\begin{tabular*}{\textwidth}{@{\extracolsep{\fill}}llrrrrrrc@{}}
\toprule
Test set & System & Miss & FA & Confusion & DER & JER & $\Delta$ & 95\% CI \\
\midrule
AMI-SDM & Clean & 7.96 & 4.14 & 3.21 & 15.31 & 22.89 & & \\
& UniDiar & 7.02 & 4.73 & 3.23 & \textbf{14.98} & 22.54 & $-0.33$ & $[-0.55,-0.09]$ \\
\addlinespace[2pt]
AliMeeting-Far & Clean & 5.20 & 4.47 & 3.43 & \textbf{13.10} & 16.68 & & \\
& UniDiar & 6.13 & 4.21 & 3.85 & 14.19 & 18.69 & $+1.09$ & $[+0.03,+2.59]$ \\
\addlinespace[2pt]
AISHELL-4 & Clean & 3.28 & 4.60 & 2.91 & 10.78 & 20.18 & & \\
& UniDiar & 3.02 & 4.69 & 3.03 & \textbf{10.73} & 20.08 & $-0.05$ & $[-0.39,+0.32]$ \\
\bottomrule
\end{tabular*}
\end{table*}

\Revision{We assign each meeting a target event coverage of} 5--25\%, 25--55\%, 55--80\%, \Revision{or} 80--95\% \Revision{with probabilities} 0.2, 0.4, 0.3, and 0.1, \Revision{respectively.}
\Revision{Coverage is the fraction of time with} at least one non-speech event.
\Revision{The corresponding budgets are} 1--3, 3--6, 6--10, and 10--14 clips per minute.
\Revision{We draw clips randomly, favoring intervals with less event activity while allowing overlap.}
For each \Revision{placement}, we draw a signal-to-noise ratio (SNR) from $\mathcal U(-5,10)$~dB and \Revision{set} the gain using the local root mean square level \Revision{of the meeting.}
The 54,767 placements use 30,821 distinct clips \Revision{and cover 49.21\% of each meeting on average.}
\Revision{We group all intervals of each annotated category on one anonymous event track per meeting.}

\textbf{\Revision{Comparisons and test sets.}}
\Revision{Our clean speaker-only baseline uses the same encoder architecture and speaker queries on the original meetings.}
We score \Revision{individual speakers on} 16 AMI-SDM, 20 AliMeeting-Far, and 20 AISHELL-4 meetings.

\Revision{We evaluate audio diarization on} 692 public DESED recordings~\cite{turpault:hal-02160855}.
\Revision{Both audio-only baselines use} 278.3\,h of AudioSet Strong\Revision{, with all speakers merged into a single speech track.}
\Revision{We reimplement the four-track BEATs~\cite{chen2023beats} system of Werning and Haeb-Umbach~\cite{werning2026audiodiarizationnewparadigm} and train it on this corpus.}
\Revision{Our SPEAR baseline uses ten event queries, treating speech as one event category.}

\subsection{\Revision{AliMeeting training and joint evaluation}}
\Revision{For the ablations, we train on} AliMeeting alone or mix it with DataSEC~\cite{fredianelliEnvironmentalNoiseDataset2025} \Revision{sounds.}
We balance 30-s blocks across speaker counts from zero to four and allow up to four event tracks per block.
We draw each source's SNR \Revision{independently} from $\mathcal U(-5,10)$~dB.
Only the joint systems receive event supervision.

\Edit{Of 1,284 30-s AliMeeting test clips, 1,035 include DESED non-speech events and 608 include at least two distinct non-speech categories. None of the nine categories appears in UniDiar's DataSEC training split.}
We sample test SNRs from $[3,10]$~dB with probability 0.7 and $[-2,3]$~dB otherwise.
\Edit{We also score speakers on the original AliMeeting-Far meetings.}

\subsection{Implementation and evaluation}
\textbf{Query capacity.}
We process 16-kHz audio with a 20-ms frame shift.
The main model uses 20-s windows with a 10-s shift for training and a 20-s shift for validation.
\Revision{Of the} 102,685 training windows from 516 recordings, \Revision{four} speaker slots cover all speakers in 99.43\% \Revision{and ten} event slots cover all events \Revision{in 97.16\%.}
\Revision{The joint} ablations use four slots per type at inference.
\Edit{During training, if the number of reference tracks exceeds the capacity of a type, we retain those with the greatest total activity.} We pad unused slots with empty tracks.

\textbf{Optimization and inference.}
\Revision{We train the main model with} 40 \Revision{examples} per GPU \Revision{using} AdamW~\cite{loshchilov2019adamw}.
\Revision{The learning rates are} \mbox{$2\times10^{-5}$} for SPEAR and $10^{-3}$ for the remaining parameters.
\Revision{We set} $(\lambda_p,\lambda_c,\lambda_a)=(0.25,0.25,0.5)$ \Revision{and threshold} activity at 0.5 after type assignment.

\Revision{Each synthetic clip fits in one 30-s inference window.}
For long meetings, we \Revision{advance} a 20-s window in 2-s steps.
Following DiariZen~\cite{10889475}, we link speakers across windows by agglomerative hierarchical clustering of WeSpeaker ResNet34-LM embeddings~\cite{wang2023wespeaker} (threshold 0.70, minimum cluster size 30).
This \Revision{permits} more than four speakers per meeting. Event \Revision{identities} remain local to each window.

\textbf{Metrics.}
We \Revision{compute} diarization error rate (DER)~\cite{bredinPyannotemetricsToolkitReproducible2017} and Jaccard error rate (JER)~\cite{ryant2019dihard} \Edit{with a zero collar and overlapping activity included.}
\emph{Speaker DER} scores \Revision{the} individual speaker \Revision{tracks.}
\emph{Non-speech event DER} excludes \Revision{all speech tracks} from both predictions and references.
For \emph{audio DER}, we take the temporal union of \Revision{the predicted} speaker tracks and retain \Revision{each event track} separately.
\Revision{The reference likewise contains one speech track and one track per non-speech category.}
\Revision{This measures temporal grouping without scoring semantic labels. Merging speakers makes audio DER insensitive to speaker identity errors that preserve overall speech activity.}

\textbf{\Revision{Uncertainty.}}
\Revision{For fixed models, we estimate} paired \Revision{95\% intervals for DER differences by} resampling meetings with replacement 3,000 times~\cite{efron1979bootstrap}.
\Edit{We pool error and reference durations per system in each draw and report the 2.5th and 97.5th percentiles of the differences.}

\begin{table*}[t]
\centering
\caption{\Revision{AliMeeting ablations (\%). \Edit{Synthetic clips are scored for both speakers and events.} Real meetings are scored for speakers only. Event DER excludes speech, whereas audio DER merges all speech into one track. False alarms can raise DER above 100\%. Bold marks the lowest DER or JER.} Dashes indicate no event outputs. Error components are rounded independently.}
\label{tab:ablation}
\footnotesize
\setlength{\tabcolsep}{3pt}
\begin{tabular*}{\textwidth}{@{\extracolsep{\fill}}lrrrrrrrr@{}}
\toprule
& \multicolumn{3}{c}{\Revision{AliMeeting--DESED mixtures}} & \multicolumn{5}{c}{\Revision{AliMeeting-Far} meetings (speaker)} \\
\cmidrule(lr){2-4}\cmidrule(l){5-9}
Configuration & Speaker DER & \Edit{Event DER} & \Edit{Audio DER} & DER & JER & Miss & FA & Confusion \\
\midrule
Clean speaker-only & 21.05 & -- & -- & 15.24 & 19.27 & 4.96 & 5.24 & 5.04 \\
Mixture speaker-only & 16.86 & -- & -- & 14.34 & 17.53 & 5.05 & 5.57 & 3.72 \\
\midrule
Framewise, fixed split & 44.31 & 121.74 & 38.44 & 44.39 & 48.09 & 35.67 & 2.10 & 6.61 \\
Generic queries, fixed split & 59.90 & 134.25 & 44.88 & 69.62 & 74.06 & 63.93 & 0.36 & 5.33 \\
\midrule
Typed queries, mask loss only & 20.12 & 39.48 & 14.08 & 18.00 & 22.01 & 4.26 & 8.23 & 5.50 \\
\quad + presence and count ($\mathcal L_{\mathrm{PC}}$) & 19.20 & 64.57 & 21.08 & 17.60 & 22.85 & 5.66 & 5.76 & 6.18 \\
\midrule
Untyped queries, learned type head & \textbf{16.24} & 30.62 & 11.36 & \textbf{14.02} & \textbf{17.50} & 5.44 & 4.89 & 3.69 \\
Typed queries, shared heads, full loss & 20.17 & 60.75 & 20.15 & 17.03 & 22.44 & 7.26 & 4.33 & 5.44 \\
\textbf{UniDiar} w/o cross-type interaction & 16.62 & 31.26 & 11.02 & 15.69 & 19.21 & 5.50 & 5.64 & 4.55 \\
\textbf{UniDiar} (separate heads, full loss) & 16.34 & \textbf{28.68} & \textbf{10.82} & 14.64 & 18.36 & 5.48 & 5.16 & 4.00 \\
\bottomrule
\end{tabular*}
\end{table*}

\section{Results and discussion}

\subsection{\Revision{One model on real recordings}}
\textbf{\Revision{Speaker diarization.}}
\Edit{Across three corpora, UniDiar achieved a macro-average speaker DER of 13.30\% (Table~\ref{tab:main}), 1.73 percentage points below DiariZen Base$+$ and 0.83 below DiariZen Large}~\cite{10889475,hanFinetuneStructuredPruning2025}.
\Edit{UniDiar (101.96M parameters) is similar in size to Base$+$ (100.5M) and about one-third the size of Large (322.7M).}
\Revision{All three used} the same 288.3\,h \Revision{of meetings, with added sounds for UniDiar.}

\Edit{Our clean speaker-only model outperformed Base$+$ on all three corpora. UniDiar's mean DER was 0.24 points higher (13.30\% vs.\ 13.06\%). On AMI-SDM, fewer misses outweighed more false alarms, lowering DER by 0.33 points (Table~\ref{tab:attribution}). On AliMeeting-Far, more misses and confusion raised DER by 1.09 points. The paired interval for AISHELL-4 included zero. Both training audio and supervision differed.}

\textbf{Audio diarization.}
On DESED, \Revision{the same UniDiar model achieved} 38.31\% audio DER, compared with 43.25\% \Revision{for event-only SPEAR and} 82.80\% \Revision{for our BEATs reimplementation.}
\Revision{Training data and output capacity differed across systems.}

\subsection{\Revision{Joint diarization on the same recordings}}
\Edit{On AliMeeting--DESED (Table~\ref{tab:ablation}), UniDiar achieved 16.34\% speaker DER and 28.68\% event DER. All nine non-speech categories were unseen during downstream supervised training. Merging speakers yielded 10.82\% audio DER and 25.25\% audio JER. In Fig.~\ref{fig:tasks}, a single track would match merged speech perfectly but miss the speaker change and overlap.}

\textbf{\Edit{Query interaction and type-specific heads.}}
\Edit{To ablate cross-type interaction, we masked self-attention between speaker and event queries. With separate heads, removing this mask lowered event DER} from 31.26\% to 28.68\%.
\Revision{Speaker DER fell} by 0.28 points on mixtures and 1.05 \Revision{on meetings.}

\Edit{With query interaction enabled, separate mask and presence heads reduced event DER from 60.75\% to 28.68\% and the audio miss rate from 15.19\% to 3.60\%. Speaker DER fell by 3.83 points on mixtures and 2.39 on meetings.}
\Edit{Event DER differed more between head designs (32.07 points) than between fixed and learned roles (1.94 points).} The results favor sharing information in the decoder while keeping the output heads separate.

\textbf{\Revision{Assigning query roles.}}
\Edit{The fixed-split baselines match eight ungated masks globally in training but retain only the first four for speech at inference. On meetings, misses accounted for 35.67 of 44.39 DER points for the framewise model and 63.93 of 69.62 for the generic decoder.}

\Edit{A binary classifier assigns each of eight untyped queries a softmax probability $p_j(\tau)$ for each type.}
\Edit{For each reference $k$ of type $\tau_k$, even if empty, global matching adds a type penalty to the gated mask cost in \eqref{eq:matching_cost},}
\begin{equation}
\mathcal C^{\mathrm{global}}_{jk}
=\mathcal C(\hat{\mathbf y}_j,\mathbf y_k)-\log p_j(\tau_k).
\label{eq:type_cost}
\end{equation}
\Revision{Both the penalty and mean type cross-entropy have unit weight.}
\Revision{At inference, the four queries with highest $p_j(\mathrm{spk})$ represent speakers and the rest represent events.}

\begin{figure}[t]
\centering
\includegraphics[width=\columnwidth]{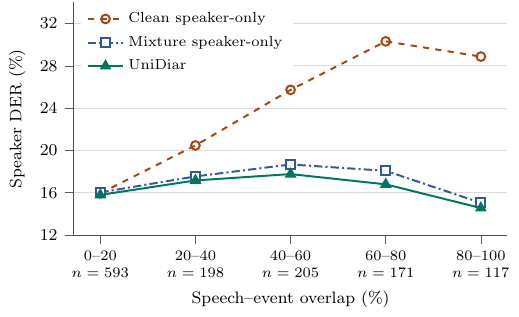}
\caption{Speaker DER \Revision{on AliMeeting--DESED by the fraction of speech time overlapping any non-speech event} ($n$ clips per bin). Only the \Revision{last} bin includes its upper endpoint.}
\label{fig:overlap}
\end{figure}

\Edit{Learned roles gave the lowest speaker DER. UniDiar scored 0.10 points higher on mixtures and 0.62 higher on meetings. Its event and audio DERs on mixtures were 1.94 and 0.54 points lower, respectively. Both role assignment and matching differed.}

\textbf{\Revision{Training objectives.}}
Adding \Revision{presence and count supervision with the gate reduced meeting false alarms} from 8.23\% to 5.76\%, \Revision{but raised audio DER on mixtures} from 14.08\% to 21.08\%.
\Revision{Adding both auxiliary heads then lowered} audio DER to 10.82\% \Revision{and non-speech event DER} from 64.57\% to 28.68\%.
\Edit{Speaker DER also fell from 19.20\% to 16.34\% on mixtures and from 17.60\% to 14.64\% on real meetings.}

\textbf{\Revision{Mixture training.}}
\Edit{Training the speaker-only model on mixtures lowered DER from 21.05\% to 16.86\% on synthetic clips, accounting for 4.19 of the 4.71 points gained over clean training. UniDiar added event queries, event losses and auxiliary supervision. Its further 0.52-point gain largely reflected fewer speaker false alarms on synthetic mixtures (6.95\% to 6.36\%).}

On real meetings, \Revision{speaker DER was} 15.24\%, 14.34\% and 14.64\% \Revision{for clean, mixture and joint training, respectively.}
\Revision{Both} paired 95\% intervals for successive differences \Revision{included zero} ($[-4.62,+0.90]$ and $[-0.27,+0.90]$ points).

\subsection{\Revision{Speech during overlapping sound events}}
\Edit{Below 20\% overlap, the three speaker DERs differed by at most 0.24 points (Fig.~\ref{fig:overlap}). At 60--80\%, DER fell from 30.32\% (clean) to 18.07\% (mixture speaker-only) and 16.79\% (UniDiar). Confusion fell from 11.31\% to 5.29\% and 4.27\%, respectively. In the highest bin, DERs were 28.88\%, 15.04\% and 14.55\%. Mixture training accounted for most of the gain at high overlap. UniDiar lowered DER by a further 0.24--1.28 points across bins. Each bin contains different clips, so these comparisons do not isolate the effect of overlap.}

\section{Conclusion}
\Edit{UniDiar jointly tracks individual speakers and anonymous non-speech categories. A single model achieved 13.30\% macro-average speaker DER across three meeting corpora and 38.31\% audio DER on DESED. In a separate study on AliMeeting--DESED mixtures, UniDiar achieved the lowest event DER (28.68\%) on nine categories unseen during downstream supervised training, while learned query roles yielded the lowest speaker DER. Mixture training accounted for most of the speaker DER reduction over clean training.}

\Revision{We link speakers across windows but group events only within each window.}
\Edit{Future work will explore cross-window event tracking and generalization to a broader range of sound categories.}

\section*{Acknowledgments}
\textbf{AI use.} The authors used OpenAI's GPT-6 series to help write experiment scripts (Section~3) and code for analyzing results and plotting Fig.~\ref{fig:overlap} (Section~4). The models also assisted in drafting and revising the abstract and Sections~1--5.
\bibliographystyle{IEEEtran}
\bibliography{reference}
\end{document}